\documentclass[10pt,conference]{IEEEtran}

\usepackage{cite}
\usepackage{amsmath,amssymb,amsfonts}
\usepackage{algorithm}
\usepackage{algorithmic}
\makeatletter\newcommand\fs@heavyruled{\def\@fs@cfont{\bfseries}\let\@fs@capt\floatc@ruled\def\@fs@pre{\hrule height.8pt depth0pt \kern2pt}\def\@fs@post{\kern2pt\hrule height.8pt depth0pt\relax\kern-13pt}\def\@fs@mid{\kern2pt\hrule\kern2pt}\let\@fs@iftopcapt\iftrue}\makeatother
\floatstyle{heavyruled}\restylefloat{algorithm}
\usepackage{graphicx}
\usepackage[table]{xcolor}
\usepackage{tikz}
\usetikzlibrary{arrows.meta,positioning,calc}
\usepackage{textcomp}
\usepackage{balance}
\usepackage{booktabs}
\usepackage[normalem]{ulem}
\definecolor{ourstint}{HTML}{F2F4F7}
\definecolor{reflink}{HTML}{215CAF}
\definecolor{codelink}{HTML}{0081FB}%
\definecolor{algcomment}{HTML}{53565A}
\usepackage[breaklinks,colorlinks,allcolors=reflink,urlcolor=black,citecolor=black]{hyperref}
\DeclareRobustCommand{\paperref}[3][]{\hyperref[#2]{#3~\ref*{#2}#1}}
\DeclareRobustCommand{\paperrefs}[3]{\textcolor{reflink}{\hyperref[#2]{#1~\ref*{#2}}, \ref{#3}}}
\makeatletter
\renewcommand*{\eqref}[1]{\hyperref[#1]{\textup{\tagform@{\ref*{#1}}}}}
\makeatother
\hypersetup{
    pdftitle={Test in Parallel, Flip in Sequence: A Delta-Encoded Ising Engine for MIMO Detection},
    pdfauthor={Seungki Hong and Taekwang Jang},
    pdfsubject={},
    pdfkeywords={},
    pdfcreator={},
    pdfproducer={}
}
\ifdefined\pdfinfoomitdate\pdfinfoomitdate=1\fi
\ifdefined\pdftrailerid\pdftrailerid{}\fi
\ifdefined\pdfsuppressptexinfo\pdfsuppressptexinfo=15\fi

\newcommand{\Ns}{N_\mathrm{s}}
\begin{document}
\bstctlcite{IEEEexample:BSTcontrol}

\title{Test in Parallel, Flip in Sequence: A Delta-Encoded Ising Engine for MIMO Detection}

\author{\IEEEauthorblockN{Seungki Hong and Taekwang Jang}
\IEEEauthorblockA{ETH AI Center, ETH Zurich}}

\maketitle
\suppressfloats[t]

\begin{abstract}
\looseness=-1
Multiuser multiple-input multiple-output receivers must separate interfering streams with limited computation.
Exact detection is intractable. Heuristic Ising detectors flip binary spins, but applying all parallel flip decisions can cause oscillations.
Our \textit{delta-encoded Ising engine} shares one Gram matrix across spin copies. Both policies test in parallel, commit one flip per cycle and update all fields.
\textit{Chord} commits all flips accepted from one snapshot. Activating one copy per coordinate (\textit{copy coloring}) and penalizing flips (pinning) stabilize its updates.
\textit{Arpeggio} uses the existing first-accept rule and re-tests later spins after each flip.
Within Chord's modeled cycle budget, one-at-a-time annealing has 2.2 times Chord's bit error rate at 16 users and 4.5 times at 32 with 16-ary quadrature amplitude modulation.
Arpeggio achieves lower error rates than default Chord at 16 and 64 users in 16 and 28 percent less time, respectively (post-layout estimates at equal clocks).
It also achieves lower error rates than re-tuned Chord at 32 and 64 users using no more modeled cycles.
Code: {\hypersetup{urlcolor=codelink}\href{https://github.com/skethz/Arpeggio}{\nolinkurl{https://github.com/skethz/Arpeggio}}}.
\end{abstract}


\section{Introduction}\label{sec:intro}
\noindent\textbf{Background:} Uplink multiuser multiple-input multiple-output (MIMO) detection is time-critical in 5G New Radio (NR) base stations~\cite{singh2024mdi,kim2021paramax}.
Reference~\cite{singh2024mdi} estimates that \uline{a 20\,MHz LTE base station needs about 8,000 detections per millisecond}, motivating \uline{parallel detector hardware}~\cite{kim2021paramax}.
Exact maximum-likelihood (ML) detection is NP-hard~\cite{verdu1989}: 32 users with 16-ary quadrature amplitude modulation (16-QAM) yield $16^{32}$ candidate vectors.
Minimum mean-square-error (MMSE) detection with successive interference cancellation (MMSE-SIC)~\cite{liu2009sic,singh2024mdi} and K-best~\cite{guo2006kbest} reduce computation but sacrifice accuracy.
The multi-stage delta Ising (MDI) detector MDI-MIMO~\cite{singh2024mdi} refines guesses through sub-problems, summing $P$ spins per real coordinate's correction.
Its amplitude-heterogeneity-corrected (AHC) coherent Ising machine (CIM)~\cite{mcmahon2016cim,leleu2019ahc} recomputes dense products each step. Other engines parallelize tests~\cite{yamamoto2021statica,zhu2026pim}; STATICA updates fields only on flips~\cite{yamamoto2021statica}.\par
\noindent\textbf{Challenge:} Three issues remain.
(i)~\textit{Parallel flips:} deterministic synchronous dynamics with symmetric couplings converge to fixed points or period-two cycles~\cite{little1974,goles1980,peretto1984}.
Pinning or inertia supports parallel updates~\cite{daipra2012pca,yamamoto2021statica,zhu2026pim}; exact colorings separate all interacting spins~\cite{heermann1990,gonzalez2011,aadit2022pbits}, requiring $P$ colors per user here.
\uline{Neither specifically separates a coordinate's copies} while keeping coordinates parallel.
(ii)~\textit{Parallel tests:} simulated annealing (SA) tests one spin at a time~\cite{heermann1990,snowball2026}.
Parallel-testing engines~\cite{okonogi2025amorphica,yamamoto2021statica} \uline{store dense couplings $\mathbf{J}$}, even for delta encoding~\cite{zhu2026pim}.
(iii)~\textit{Comparison cost:} \uline{step counts omit differences in field-update work}~\cite{okonogi2025amorphica}.

\begin{figure}[t]
\centering
\includegraphics[width=\columnwidth]{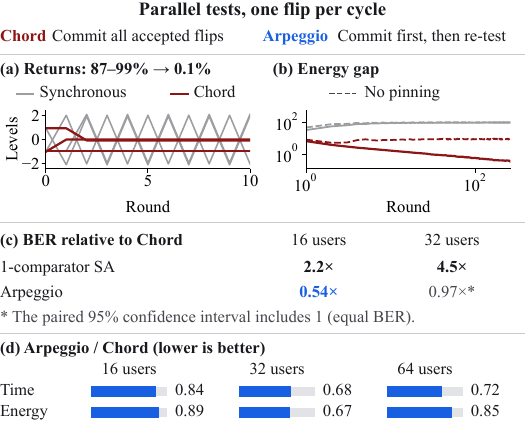}
\par\vspace{-9.6pt}
\caption{In (a) and (b), 16 users transmit 16-QAM symbols to a receiver with 16 antennas. The received signal-to-noise ratio is 20\,dB. Rounds test active spins in parallel and apply accepted flips. (a)~For each of three symbol components, the vertical axis shows the change from its initial estimate in level steps, with up to two steps in either direction ($K=2$). Returns undo the last round's change (all coordinates and rounds, 200 sub-problems each at $K=1,2$). (b)~Mean scaled squared signal error gap (candidate minus transmitted, $K=1$). (c,d)~Ratios to default Chord (gray bars in d). (c)~We compare 16-QAM bit error rates (BER) with each detector limited to default Chord's modeled cycle count. On this delta encoding, we model serial simulated annealing (SA) with one comparator. (d)~Layout estimates per detection (time, energy) use matched inputs and clocks (1.00/1.00/1.20\,ns for 16/32/64 users, \paperref{tab:asic}{Table}).}
\label{fig:mech}
\vspace{-13pt}
\end{figure}

{\setlength{\fboxsep}{4pt}%
\par\vspace{3pt}\noindent\colorbox{ourstint}{\parbox{\dimexpr\columnwidth-2\fboxsep\relax}{\textbf{Question:} \textit{Given a cycle budget, should MIMO detectors keep all parallel decisions or re-test after each flip?}}}\par\vspace{3pt}}

\noindent\looseness=-1\textbf{Approach:} (i)~\textit{Chord} combines pinning with \textit{copy coloring}, which \uline{activates one copy per coordinate}. It commits all flips accepted from one snapshot in sequence without re-testing.
(ii)~\textit{Arpeggio} commits the first accepted flip, then re-tests later spins on updated fields (first-accept SA~\cite{witte1991,sohn1995}). Our \textit{delta-encoded Ising engine} commits one flip per cycle for both and \uline{tests from the Gram matrix}, using $1/P^2$ of $\mathbf{J}$'s coupling memory.
(iii)~Our model \uline{accounts for decision and field-update cycles}; SA tests one spin per cycle.

\noindent\textbf{Results \& Scientific Contributions:}
\begin{itemize}[\setlength{\IEEElabelindent}{0pt}\setlength{\topsep}{0pt}]
\clubpenalty=10000
\item \textbf{(i) Stable parallel flips.} Copy coloring with pinning cuts period-two returns from 87--99\% to \textbf{0.1\%} of coordinate-rounds. Random dilution does not significantly improve bit error rate (BER) over Chord (\paperrefs{Sections}{sec:mech}{sec:results}).
\item \textbf{(ii) Gram-based parallel tests.} Routed Chord in GlobalFoundries 22\,nm (GF22) costs an estimated 2.7--3.6\,pJ per nominal spin decision across 32--128 lanes and workloads. Chord also runs on a B200 GPU (\paperrefs{Sections}{sec:impl}{sec:res-hw}). Within Chord's modeled cycles, re-tuned one-comparator SA has \textbf{2.2/4.5$\times$} Chord's BER at 16/32 users with 16-QAM (\paperref{sec:res-price}{Section}).
\item \textbf{(iii) Policy comparison.} \uline{Arpeggio beats default Chord at 16/64 users} in \textbf{0.84/0.72$\times$} its routed time at equal clocks, and re-tuned Chord at 32/64 users with no more modeled cycles (\paperref{sec:res-price}{Section}).
\end{itemize}

\section{Preliminaries and Related Work}\label{sec:background}
\subsection{Delta Encoding and Synchronous Updates}
Stacking real and imaginary parts for $N_t$ users and $N_r$ receive antennas gives $\mathbf{y}=\mathbf{H}\mathbf{x}+\mathbf{n}$~\cite{singh2022rimimo}: received vector $\mathbf{y}$, transmitted levels $\mathbf{x}$, channel matrix $\mathbf{H}\in\mathbb{R}^{2N_r\times2N_t}$, white Gaussian noise $\mathbf{n}$.
Levels $x_m$ lie in $\{\pm1\}$ for quadrature phase-shift keying (QPSK) or $\{\pm1,\pm3\}$ for 16-QAM; $\mathbf{H}$ absorbs normalization factors $1/\sqrt2$ and $1/\sqrt{10}$, respectively.

\looseness=-1 Delta encoding~\cite{singh2024mdi} corrects guess $\mathbf{x}_g$ by $\mathbf{d}$, giving candidate $\mathbf{x}_g+\mathbf{d}$ before clipping.
A radius of $K$ constellation-level steps uses $P=2K$ binary spins per real coordinate: $D=2N_t$ coordinates, $N=PD$ spins, $s_i\in\{-1,+1\}$.
Each correction sums $P$ copies and spans $\pm K$ levels. One flip changes $d_m$ by $\pm2$ (one level). At $K=1$, flipping both $-1$ copies takes $d_m$ from $-2$ to $+2$, skipping 0.
In matrix form, $\mathbf{d}=\mathbf{M}\mathbf{s}$ with $\mathbf{M}=\mathbf{1}_{1\times P}\otimes\mathbf{I}_D$; $\mathbf{1}$ denotes ones, $\mathbf{I}_D$ the identity, and $\otimes$ the Kronecker product.

Detection minimizes the squared error between received and predicted signals.
With residual $\bar{\mathbf{y}}=\mathbf{y}-\mathbf{H}\mathbf{x}_g$ and Gram matrix $\mathbf{G}=\mathbf{H}^{\mathsf T}\mathbf{H}$, this error becomes the Ising energy
\begin{equation} \|\bar{\mathbf{y}}-\mathbf{H}\mathbf{M}\mathbf{s}\|^2=E(\mathbf{s})=-\mathbf{h}^{\mathsf T}\mathbf{s}-\mathbf{s}^{\mathsf T} \mathbf{J}\mathbf{s}+\mathrm{const},\label{eq:ising} \end{equation}
where $\mathbf{h}=2\mathbf{M}^{\mathsf T}\mathbf{H}^{\mathsf T}\bar{\mathbf{y}}$ gives individual-spin biases and $\mathbf{J}=-\mathrm{offdiag}(\mathbf{1}_P\mathbf{1}_P^{\mathsf T}\otimes\mathbf{G})$ gives pairwise couplings.
$\mathrm{offdiag}$ zeros diagonal terms, constant because $s_i^2=1$.
Each coordinate's copies form a clique (all pairs coupled by $-G_{mm}$).
MDI~\cite{singh2024mdi} refines MMSE and, for 16-QAM, MMSE-SIC guesses~\cite{liu2009sic} through anneals (randomized spin searches; \paperref{sec:setup}{Section}).
It clips candidates and minimizes $\|\mathbf{y}-\mathbf{H}\mathbf{x}\|^2$, retaining starting guesses even when no sub-problems exist.

A stochastic cellular automaton (SCA) tests all spins against one pre-update state, then applies all accepted flips~\cite{daipra2012pca,yamamoto2021statica}.
With local field $\mathbf{u}=\mathbf{h}+2\mathbf{J}\mathbf{s}$, flipping spin $i$ ($s_i\gets-s_i$) alone changes energy by $\Delta E_i=2s_iu_i$; negative values lower energy.
The flip is accepted when
\begin{equation} s_iu_i+q<r_i,\qquad r_i\sim\mathcal{U}[-2T,2T),\label{eq:sca} \end{equation}
where temperature $T$ sets the range of independent uniform draws $r_i$.
At $T=0$, $r_i=0$: pinning $q\ge0$ requires an energy decrease exceeding $2q$.
Positive $T$ can allow energy-increasing moves.
Simultaneous flips interact, so their total energy change need not equal $\sum_i\Delta E_i$ over those spins.
Pinning is established in SCA~\cite{daipra2012pca,yamamoto2021statica}; the probabilistic Ising machine with inertia (PIMI)~\cite{zhu2026pim} uses related inertia with different activation and noise laws.
Our new engine and copy coloring use Anechoic's rule~\cite{anechoic2026} without its Onsager (previous-spin) term.

\subsection{Related Work}
\emph{Update principles.} Asynchronous Gibbs sampling trades bias for parallelism~\cite{desa2016}.
Digital Annealer parallel trial~\cite{aramon2019}, rejection-free sampling~\cite{bortz1975} and Snowball's roulette-wheel mode~\cite{snowball2026} test together but flip one spin; Amorphica~\cite{okonogi2025amorphica} supports SA, Digital Annealer and parallel flips with per-spin comparators and a priority encoder.

\emph{Other searches and receivers.} Alternatives use quantum annealing~\cite{kim2019quamax}, tempering~\cite{kim2021paramax}, modified representations~\cite{sajeeb2026pt,zeng2025hopbit,grimaldi2026dpim}, simulated bifurcation~\cite{seah2025esb,takabe2023dusb}, K-best~\cite{guo2006kbest}, sphere decoding~\cite{agrell2002closest}, expectation propagation (EP)~\cite{cespedes2014ep}, or learned detectors~\cite{he2020oampnet,pratik2021remimo,ye2025channelnet,zhou2026gfm,lu2026gd4}.
MMGaP/MMGaP-E~\cite{singh2025mmgap} and our MDI-AHC reimplementation use different GPU CIM pipelines. Parallel Markov-chain Monte Carlo hardware trades samples for throughput~\cite{auras2015mcmc}. Other Ising hardware~\cite{sreedhara2023oim,goru2026doim140,wu2026cobi} differs in encodings, channels and implementations, preventing matched cost comparisons.
Learned detectors and some physics-inspired methods are untested.

\section{A Shared Datapath for Parallel and Sequential Flips}\label{sec:method}
\subsection{Why Synchronous Delta Copies Oscillate}\label{sec:mech}
Define $\mathbf{b}=2\mathbf{H}^{\mathsf T}\bar{\mathbf{y}}$ and $v_m=b_m-2(\mathbf{G}\mathbf{d})_m$.
Copy $c$ of coordinate $m$ has local field $u_{c,m}=v_m+2G_{mm}s_{c,m}$, so its flip test uses the shared field $v_m$:
\begin{equation} s_{c,m}u_{c,m}=s_{c,m}v_m+2G_{mm}.\label{eq:copy} \end{equation}

\emph{Proposition 1.} Under~\eqref{eq:ising} and~\eqref{eq:sca}, coordinate $m$'s sign-$\sigma$ copies share a deterministic flip margin.
If $\sigma v_m<-(2G_{mm}+q+2T)$, all $n_\sigma$ such copies flip synchronously, moving $d_m$ by $n_\sigma\le P$ levels.
At $T=0$, periodic orbits have period at most two.
\emph{Proof sketch.} Substituting $\mathbf{J}$ into $\mathbf{u}$ gives~\eqref{eq:copy}; only $s_{c,m}$ depends on the copy.
Since $r_i\ge-2T$, the stated inequality guarantees acceptance for every noise draw.
At $T=0$, the update is $\mathbf{s}\gets\mathrm{sign}(\mathbf{h}+(2\mathbf{J}+q\mathbf{I})\mathbf{s})$, retaining the current spin at zero field.
An arbitrarily small positive diagonal perturbation enforces this tie rule while preserving nonzero signs.
This symmetric threshold network has no cycles longer than two~\cite{goles1980,peretto1984}.\nobreak\hfill$\square$

\emph{Shared margins cause coherent flips.} An overshoot can reverse $v_m$, making copies flip back next round (\paperref[(a)]{fig:mech}{Fig.}).
Cross-coordinate terms have random signs; like-signed copies share deterministic margins and flip probabilities. Outside Proposition~1's guaranteed-flip regime, independent $r_i$ draws can separate decisions.
On 200 sub-problems around an incorrect MMSE guess (P1: $16\times16$ 16-QAM, 20\,dB), synchronous updates with $q=0.4$ and $T=0.3$ show period-two returns, $d_m(k+2)=d_m(k)\neq d_m(k+1)$, in 87\% ($K=1$) and 99\% ($K=2$) of coordinate-rounds.
They flip 56.1 of 64 and 126.8 of 128 spins per round; no run reaches the transmitted solution's energy (\paperref[(b)]{fig:mech}{Fig.}).

\subsection{Desynchronization and Pinning}\label{sec:schedule}
\emph{One copy per coordinate.} Chord activates copy $k\bmod P$ of every coordinate in round $k$, forming a copy bank.
With this \textit{copy coloring}, $P$ rounds make a sweep (\paperref{alg:antiphase}{Algorithm}).
``Parallel flips'' means testing all $D$ coordinates from one field snapshot (line~4), then committing accepted flips sequentially without re-testing (line~6; \paperref{fig:layout}{Fig.}, top). Best-state tracking compares energies at round ends.
A $P$-clique needs at least $P$ colors, so this coloring is minimal for separating copies; each $d_m$ moves at most one level per round.

\emph{Relation to exact coloring.} Because coupled coordinates remain active together, copy coloring is a heuristic rather than exact chromatic Gibbs sampling~\cite{gonzalez2011}.
In the real-valued model, each user's in-phase and quadrature columns are orthogonal; a proper coloring of the full graph needs $N/2$ colors.
Random dilution instead activates each spin with probability $1/P$, matching the average activity. Pinning $q$ suppresses the remaining synchrony across coordinates.

\emph{Default setting.} An anneal uses $L=128P$ rounds with constant $T_k=0.3$ and $q=0.4$, tuned at 16 users and normalized by the sub-problem's $\max_{i,j}(|h_i|,|J_{ij}|)$.

\begin{algorithm}[!t]
\caption{One Chord Anneal on a Sub-Problem}
\label{alg:antiphase}
\footnotesize
\renewcommand{\algorithmiccomment}[1]{\hfill\textcolor{algcomment}{\emph{#1}}}
\begin{algorithmic}[1]
\REQUIRE $\mathbf{G}$, $\mathbf{b}$; $P$ copies; $L$ rounds; temperatures $T_k$; pinning $q$
\STATE $\mathbf{s}\gets$ random $P\times D$ spins;\; $\mathbf{d}\gets\mathbf{M}\mathbf{s}$;\;
$\mathbf{v}\gets\mathbf{b}-2\mathbf{G}\mathbf{d}$;\; $E\gets E(\mathbf{s})$ by~\eqref{eq:ising};\; $(\mathbf{s}^\star,E^\star)\gets(\mathbf{s},E)$
\FOR{$k=0$ \TO $L-1$}
\STATE $c\gets k\bmod P$ \COMMENT{select one copy bank}
\STATE $\mathcal M\gets\{m: s_{c,m}v_m+2G_{mm}+q<r_m\}$, $r_m\sim\mathcal{U}[-2T_k,2T_k)$
\FOR{each $m\in\mathcal M$ in any order (same end state; no new decisions)}
\STATE $E\gets E+2(s_{c,m}v_m+2G_{mm})$; $\mathbf{v}\gets\mathbf{v}+4s_{c,m}\mathbf{G}_{:,m}$; flip $s_{c,m}$
\ENDFOR
\STATE \textbf{if} $E<E^\star$ \textbf{then} $(\mathbf{s}^\star,E^\star)\gets(\mathbf{s},E)$
\ENDFOR
\RETURN $\mathbf{s}^\star$
\end{algorithmic}
\end{algorithm}

\subsection{Cycle Costs of the Update Policies}\label{sec:cycles}
For one anneal with fixed field lanes, each decision step and each flip updating all fields from a coupling row costs one cycle:
\begin{equation} C_\mathrm{Ch}=L+F,\;\; C_\mathrm{SA}=SN+F_\mathrm{SA},\;\; C_\mathrm{PT}=\tau(1+\ell),\label{eq:cycles} \end{equation}
where $F$ and $F_\mathrm{SA}$ count flips, $L$ counts Chord's rounds, and $S$ counts SA sweeps.
Parallel trial (PT) tests all $N$ spins per iteration and selects one through a reduction of depth $\ell=\lceil\log_2N\rceil$; $\tau$ counts iterations.
Omitting PT's flip-update cost favors PT. Over 128 sweeps (equal decisions), one-comparator SA costs 23--59$\times$ Chord's cycles: Chord tests $D$ spins together but averages only 0.12--0.68 flips/round.

Arpeggio's first-accept SA~\cite{witte1991,sohn1995} visits each copy bank once per sweep. It tests its $D$ spins using~\eqref{eq:sca}, flips the first accepted in index order, then re-tests later spins on updated fields, reproducing a sequential scan.
For $F_\mathrm{FA}$ flips, $C_\mathrm{FA}=SP+2F_\mathrm{FA}-F_\mathrm{L}$: bank tests plus an update and re-test per flip, excluding re-tests for $F_\mathrm{L}$ flips at a bank's last spin.
Four interleaved contexts (\paperref{sec:setup}{Section}) could hide PT's selection depth; throughput is not modeled.

\subsection{GPU and GF22 Implementations}\label{sec:impl}
\emph{GPU kernel.} Each sub-problem uses one thread block and each anneal one warp.
Shared memory holds 16-bit integer $\mathbf{J}$, unlike the ASIC.
Lanes compare locally; a warp ballot collects accepted flips. Each flip reads one coupling row.
With counter-based Philox~\cite{salmon2011philox}, our Chord, AHC ($K\le2$) and PIMI kernels are bit-identical on B200 and RTX 5090.

\begin{figure}[!t]
\centering
\includegraphics[width=\columnwidth,trim=3pt 3pt 3pt 3pt,clip]{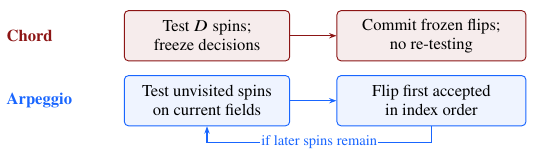}\par
\smallskip
\includegraphics[width=\columnwidth]{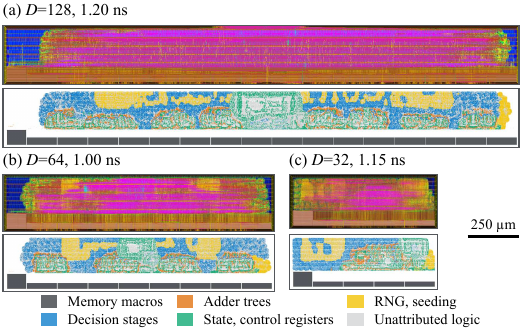}
\par\vspace{-12.7pt}
\caption{Top: one copy bank; frozen Chord decisions versus Arpeggio re-tests. Both commit sequentially with current fields and pre-flip signs, updating all $D$ fields.
Bottom: same-scale routed Chord GF22 layouts at typical-corner clocks. Upper: Innovus routing colors; lower: cells by RTL function, excluding filler/tap/decap. Memories occupy 23--26\% of placed cell area.}
\label{fig:layout}
\vspace{-12.5pt}
\end{figure}

\emph{ASIC datapath.} Separate Chord and Arpeggio register-transfer-level (RTL) variants share a datapath design, storing $\mathbf{G}$ once instead of $\mathbf{J}$'s $P^2$ blocks of $-\mathbf{G}$.
Each coordinate's $P$ copies share one field lane~\eqref{eq:copy}, with 14-bit couplings, 24-bit fields, 27-bit comparisons and 16-bit xorshift uniforms.
Each lane's 24-bit accumulator adds a coupling scaled by $\{\pm1,\pm2,\pm3\}$ through shift-add ($\pm2,\pm3$ only at initialization).
A 16-by-18-bit multiplier scales uniforms by $T_k$; no general multiply--accumulate unit is needed.
\paperref{fig:layout}{Fig.}'s adder trees accumulate and compare.

\emph{Schedule cost.} Copy coloring needs $D$ fixed comparators. Spatial dilution needs $P\times$ as many, at least 2.1--$7.1\times$ the random bits per round, and $N$ mask gates.

\emph{Implementation checks.} Both RTL variants ($D=32$, 64, 128) pass design-rule, connectivity and formal-equivalence checks through mapping and routing, with memories black-boxed (\paperref{fig:layout}{Fig.}, \paperref{tab:asic}{Table}).
RTL matches fixed-point models: cycle for cycle on Chord's table streams, flip for flip on captured Arpeggio sub-problems (Philox numbers).
Power runs annotate all flip-flops and inputs. Chord meets setup/hold at typical (TT) clocks and setup/internal hold at slower (SS) clocks. Hold checks cover these two corners (\paperref{tab:asic}{Table}, note c for Arpeggio).

\section{Experimental Setup}\label{sec:setup}
\begin{table}[t]
\centering
\caption{Comparisons with Default Chord}
\label{tab:comparisons}
\vspace{-5pt}%
\footnotesize
\setlength{\tabcolsep}{2pt}
\begin{tabular}{lll}
\toprule
Variant & Matched & Outcome vs.\ Chord\\
\midrule
\rowcolor{ourstint}\textbf{Arpeggio} & \textbf{Cycles ({\boldmath$B=1$})} & \textbf{Lower BER or unresolved}\\
\rowcolor{ourstint}\textbf{SA\textsuperscript{a}, PT\textsuperscript{b}} & \textbf{Cycles ({\boldmath$B=1$})} & \textbf{Higher BER}\\
SA\textsuperscript{a} & Sweeps & Lower BER; P3 unresolved\\
Ingredient removals & Rounds & Higher BER\\
Dilution & Activity & BER ratio 0.9--1.4$\times$\\
Lockstep & Activity & BER ratio 2--4$\times$\\
MDI-AHC & Anneal counts & Higher BER\\
\bottomrule
\end{tabular}\\[2pt]
\parbox{0.98\columnwidth}{$B=1$: default Chord's modeled cycle budget. BER ratios: variant/Chord. $^\mathrm{a}$One-comparator SA. $^\mathrm{b}$Parallel trial (PT): $1+\ell$ cycles/iteration.}
\par\vspace{-11.3pt}
\end{table}

\emph{System.} We evaluate hard decisions on uplink $N_t\times N_r$ channels with i.i.d.\ Rayleigh fading, perfect channel knowledge and Gray mapping.
Received signal-to-noise ratio (SNR) per antenna is $N_tE_s/N_0$, with $E_s=1$.
The operating points are P1 ($16\times16$ 16-QAM, 20\,dB), P2 ($32\times32$ 16-QAM, 22\,dB), P3 ($32\times32$ QPSK, 14\,dB), and $64\times64$ 16-QAM at 22\,dB.

\emph{MDI search budget.} Each stage recomputes $R_g=\min(R_{\max},\lfloor\|\mathbf{H}^{\mathsf T}\bar{\mathbf{y}}\|/\bar G\rfloor)$ from the current guess $g$; $R_{\max}$ caps the radius and $\bar G$ is the mean $G_{mm}$.
Each sub-problem $K=1,\dots,R_g$ receives $\lceil\Ns/(R_1+R_2)\rceil$ anneals from nominal budget $\Ns$. For QPSK, set $R_2=0$.
MDI-AHC uses 512 Runge--Kutta steps per anneal.

\emph{Baselines.} We compare MMSE-SIC, K-best~\cite{guo2006kbest} with 32--128 candidates, a sphere-decoder proxy~\cite{agrell2002closest} at 16 users, and MDI-AHC at matched and published settings.
Published MDI uses $\Ns=64$ ($16\times16$) or 128 ($32\times32$), $R_{\max}=3$ and eight stages for 16-QAM; QPSK uses one stage, $R_{\max}=1$ and $\Ns=64$.
When sphere searches hit the cap (0.02--0.6\%), the fallback takes the other detectors' lowest-metric output if it improves on the transmitted solution's metric; otherwise it counts the search as correct. This is neither exact ML BER nor a proven lower bound.

Flip policies are Arpeggio, one-comparator Metropolis SA, parallel trial (\paperref{tab:comparisons}{Table}), and schedules with 1 to $N/2$ colors. Above $P$, a color pairs a copy index with a user group.
Each policy received at least Chord's tuning effort. Several grid searches selected boundary values. SA and Arpeggio also tuned the start (random or $\mathbf{d}=\mathbf{0}$).
Unspecified MDI-MIMO details were resolved in its favor or had no measurable effect. Reading ``$\mathcal{N}(0,0.001)$'' as a variance rather than standard deviation lowers MDI-AHC's BER 7.4--21.6$\times$.

\begin{table}[!t]
\caption{What Makes Parallel Flips Stable? Absolute Chord BER, Then BER Ratios to Chord (Lower Is Better)}
\label{tab:abl}
\vspace{-5pt}%
\centering
\footnotesize
\setlength{\tabcolsep}{1.8pt}
\begin{tabular}{@{}lccc@{}}
\toprule
Variant & P1 & P2 & P3\\
\midrule
\rowcolor{ourstint}\textbf{Chord (BER)} & {\boldmath$7.2\times10^{-4}$} & {\boldmath$4.0\times10^{-4}$} & {\boldmath$6.5\times10^{-6}$}\\
\midrule
\multicolumn{4}{@{}l}{\emph{Ingredient removals and a replacement}}\\
Copy coloring off & 26 & 23 & 2{,}860\\
Pinning off, $q=0$ & 7.1 [5.4, 9.4] & 20 & 2{,}170\\
Coord.-scaled $q$\textsuperscript{a} & 6.3 [4.8, 8.4] & 9.3 [7.1, 12] & 819\\
\midrule
\multicolumn{4}{@{}l}{\emph{Matched-activity schedules}}\\
Dilution to $1/P$ & 0.93 [0.70, 1.22] & 1.04 [0.81, 1.32] & 1.38 [1.12, 1.68]\textsuperscript{b}\\
Lockstep copies & 2.2 [1.6, 3.1] & 3.9 [3.0, 5.2] & --\\
\midrule
\multicolumn{4}{@{}l}{\emph{Other search controls}}\\
Final state & 1.07 [0.82, 1.41] & 1.03 [0.82, 1.29] & 0.94 [0.47, 1.93]\\
Onsager term & 0.84 [0.64, 1.08] & 0.71 [0.56, 0.89] & 1.38 [0.62, 3.58]\\
PIMI update & 3.6 [2.7, 4.9] & 6.5 [5.0, 8.4] & 156\\
One-comparator SA\textsuperscript{c} & 0.30 [0.20, 0.42] & 0.40 [0.30, 0.53] & 1.02 [0.35, 2.70]\\
Symbol-level\textsuperscript{d} & 0.37 [0.24, 0.52] & 5.6 [4.2, 7.4] & 1{,}140\\
Symbol-level, diluted & 0.59 [0.41, 0.83] & 13 [10, 17] & --\\
\midrule
\multicolumn{4}{@{}l}{\emph{Detector references}}\\
MDI-AHC, equal $N_\mathrm{s}$ & 1.51 [1.11, 2.03] & 6.5 [4.8, 8.6] & 1{,}200\\
K-best, 32 & 0.31 [0.21, 0.46] & 0.53 [0.38, 0.75] & 1.62 [0.78, 3.76]\\
\bottomrule
\end{tabular}
\\[2pt]
\parbox{0.98\columnwidth}{\footnotesize $\Ns=32$, 8 and 8 at P1--P3; --: not run. $^\mathrm{a}$Pinning $q_0+\alpha\,2KG_{mm}$ without copy coloring; $\alpha$ and $T$ re-tuned per point, $q_0=0.4$. $^\mathrm{b}$2{,}000{,}000 uses. $^\mathrm{c}$128 sweeps (equal decisions); \paperref{fig:price}{Fig.} re-tunes each $S$.
$^\mathrm{d}$Our synchronous heat bath on $\mathbf{d}$ with $\pm1$-level proposals, tuned at P1 and re-tuned at P2/P3. Brackets: paired 95\% CIs; omitted CIs (ratios $\ge20$) exclude 1. PIMI uses our implementation of Zhu et al.\ (2026)'s rule without copy coloring. For P3 MDI-AHC, see \paperref{tab:ber}{Table}, note b.}
\par\vspace{-10pt}
\end{table}

\emph{Statistics.} A channel use is one transmitted symbol vector. Detectors share held-out uses. In \paperref{tab:ber}{Table}, selecting SA's settings on the scored uses favors SA.
Unless stated, each point runs to 100 erroneous uses (any bit error) or $10^7$ bits.
Target SNRs interpolate log-linearly at the last downward crossing.
We bootstrap 95\% confidence intervals (CIs) over uses, pairing shared uses for differences/ratios; \emph{unresolved} means the paired CI includes equality.

\emph{Measurement.} Whole-MDI GPU times are synchronized three-run medians per detection on an exclusive B200 (batch 500/2,000 at P1/P3), excluding draw preparation. They measure inverse throughput, not latency.
ASIC estimates combine mean replay cycles over all uses (even without sub-problems), clock period and power from a short detection subset (exceptions: \paperref{tab:asic}{Table}, note d).
One four-context engine replays sub-problems in order, overlapping flips and decisions across contexts; it reloads $\mathbf{G},\mathbf{b}$ only on change.
Estimates exclude schedule loading, MMSE, MMSE-SIC, radii, mapping, candidate selection, transfers and stalls.

\emph{Implementation.} PyTorch gives floating-point BER for 16--64 users and \paperref{tab:abl}{Table}'s ablations (RTX 5090, B200). \paperref{tab:asic}{Table} uses fixed-point models. ASIC tools: Genus, Innovus, Conformal~\cite{innovus2025}.

\section{Results}\label{sec:results}
\subsection{What Makes Parallel Flips Stable}\label{sec:res-mech}

\begin{figure*}[!t]
\centering
\includegraphics[width=\textwidth]{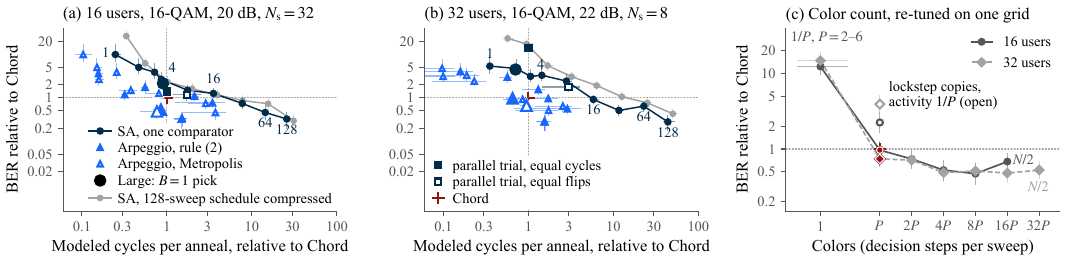}
\par\vspace{-14.3pt}
\caption{(a,b)~BER and cycles relative to default Chord (lower-left is better). At $B=1$ (dotted cross, best settings enlarged), Arpeggio wins or is unresolved. One-comparator SA and PT ($1+\ell$ cycles/iteration) trail.
SA is re-tuned per $S=1$--4, 8, \ldots, 128 sweeps (labels), with cycles from~\eqref{eq:cycles}. Arpeggio's $C_\mathrm{FA}$ varies with temperature (unconnected points). It uses rule~\eqref{eq:sca} at $S\ge4$ or uncosted per-lane Metropolis units. P1-tuned PT matches cycles (filled squares) or flips (open squares, $\tau=F$). Gray curves compress \paperref{tab:abl}{Table}'s cooling (a) or \paperref{tab:ber}{Table}'s colder schedule (b) to $S$. Horizontal bars span $K=1$--3 about the mean cycle count. Vertical bars give paired 95\% CIs. (c)~$P$ colors (red) capture most of the gain.}
\label{fig:price}
\vspace{-11pt}
\end{figure*}

\emph{Disabling either mechanism raises default Chord's BER.} Without copy coloring ($q=0.4$), BER rises 26/23$\times$ at P1/P2 and reaches MMSE's $1.9\times10^{-2}$ at P3 (\paperref{tab:abl}{Table}).
Neither coordinate-scaled pinning nor PIMI substitutes for coloring.
On a wider $(q,T)$ grid without coloring, the best constant pinning gives 7.1$\times$ [4.5, 14] Chord's BER at P1, selected and scored on 4,000 uses per cell.
With both mechanisms, returns affect 0.1\% of coordinate-rounds, or 10--11\% of those with a flip (\paperref[(a)]{fig:mech}{Fig.}). Without pinning, these rise to 14--15\% and 41--45\%.

\emph{Low activity alone is insufficient.} Lockstep updates activate a coordinate's $P$ copies together with probability $1/P$.
Despite matching average activity, they raise BER 2.2--3.9$\times$ (\paperref[(c)]{fig:price}{Fig.}). Random dilution is significantly worse than Chord only at P3, with a BER ratio of 1.38$\times$ [1.12, 1.68].

\emph{Other controls.} A copy-free symbol heat bath wins only at 16 users; it loses at P2/P3 even re-tuned or, at P2, diluted.
Returning the final rather than best recorded state $\mathbf{s}^\star$ is unresolved. The Onsager term helps only at P2 (0.71$\times$ Chord's BER).

\subsection{Test in Parallel, Flip in Sequence}\label{sec:res-price}
\begin{table}[!t]
\caption{Required SNR (\textnormal{dB}) at BER $10^{-3}$ / $10^{-4}$; Lower Is Better}
\label{tab:ber}
\vspace{-5pt}%
\centering
\footnotesize
\setlength{\tabcolsep}{2.6pt}
\begin{tabular}{@{}lcccc@{}}
\toprule
 & \multicolumn{2}{c}{16-QAM} & \multicolumn{2}{c}{QPSK}\\
\cmidrule(lr){2-3}\cmidrule(lr){4-5}
Detector & $16\times16$ & $32\times32$ & $16\times16$ & $32\times32$\\
\midrule
MMSE-SIC & 24.5/27.2 & 25.1/27.3 & 14.7/16.8 & 14.9/17.1\\
K-best, 32 candidates & 19.1/20.5 & 20.8/22.5 & 11.1/12.6 & 11.6/12.8\\
Sphere-decoder proxy & 18.4/19.7 & -- & 11.0/12.6 & --\\
\midrule
\multicolumn{5}{@{}l}{\emph{MDI, published anneal counts\textsuperscript{a}}}\\
MDI-AHC & 19.6/22.8 & 20.3/22.8 & 11.8/13.7 & 13.2/15.2\textsuperscript{b}\\
\rowcolor{ourstint}\textbf{Chord} & 19.0/22.1 & 18.6/20.8 & 11.1/12.6 & 10.6/12.1\\
SA, 128 sweeps\textsuperscript{c} & 18.6/20.7 & -- & -- & --\\
\midrule
\multicolumn{5}{@{}l}{\emph{MDI, $N_\mathrm{s}=8$}}\\
MDI-AHC, $N_\mathrm{s}=8$ & 21.8/24.6 & 23.0/25.6 & -- & --\\
\rowcolor{ourstint}\textbf{Chord, {\boldmath$N_\mathrm{s}=8$}} & 21.1/24.2 & 20.9/23.6 & -- & --\\
SA, 128 sweeps\textsuperscript{c} & -- & 19.6/22.7 & -- & --\\
\bottomrule
\end{tabular}
\\[2pt]
\parbox{0.98\columnwidth}{\footnotesize --: not run. Crossing CI widths: 0.16 to over 0.9\,dB. $^\mathrm{a}$Published $\Ns$ (\paperref{sec:setup}{Section}). $^\mathrm{b}$Our one-stage AHC trails the published curve by 0.95\,dB; no gain over that curve is claimed. $^\mathrm{c}$128 sweeps (equal decisions); the better of two coolings on scored uses. Only the colder run extends to $10^{-4}$ at 32 users.}
\par\vspace{-11.7pt}
\end{table}

\begin{table*}[!t]
\caption{Chord and Arpeggio (GF22): Post-Layout Command-Replay Estimates at 0.80\,V, 25\,$^\circ$C; Host Work, Glitch Power Excluded}
\label{tab:asic}
\vspace{-5pt}%
\centering
\footnotesize
\setlength{\tabcolsep}{2.2pt}
\newcommand{\matchedworkloads}[4]{%
  \multicolumn{10}{@{}l@{}}{%
    \makebox[0.34\textwidth][l]{#1}%
    \makebox[0.215\textwidth][l]{\textbf{16 users}\enspace #2}%
    \makebox[0.215\textwidth][l]{\textbf{32 users}\enspace #3}%
    \textbf{64 users}\enspace #4}}
\begin{tabular}{@{}llccccrrr>{\columncolor{ourstint}[\tabcolsep][0pt]}r@{}}
\toprule
Engine & Workload & BER\textsuperscript{a} & MHz TT (SS) & Die, mm$^2$ & Power, mW & \textmu s/det. & nJ/det. & Det./s/mm$^2$ & \textbf{pJ/nom.\ dec.\textsuperscript{b}}\\
\midrule
\matchedworkloads{\textit{Chord}\quad Equal-clock reference\textsuperscript{d}}
  {67.2\,\textmu s, 91.9\,mW}{21.8\,\textmu s, 174\,mW}{41.8\,\textmu s, 206\,mW}\\
$D=32$ & $16\times16$ 16-QAM, 31.02\,dB, $K=1$, $N_\mathrm{s}=4$ & $8.7\times10^{-4}$ & 870 (571) & 0.190 & 63.6 & 1.42 & 90.6 & $3.7\times10^{6}$ & \textbf{2.8}\\
 & $16\times16$ 16-QAM, 31.02\,dB, MDI, $N_\mathrm{s}=8$ & $0$ obs. &  &  & 64.9 & 1.00 & 65.1 & $5.2\times10^{6}$ & \textbf{2.9}\\
 & $16\times16$ 16-QAM, 20\,dB, MDI, $N_\mathrm{s}=32$ & $6.7\times10^{-4}$ &  &  & 71.1 & 77.2 & 5{,}490 & $6.8\times10^{4}$ & \textbf{2.7}\\
$D=64$ & $32\times32$ QPSK, 14\,dB, 1-stage MDI, $N_\mathrm{s}=8$ & $0$ obs. & 1{,}000 (667) & 0.366 & 179 & 2.55 & 456 & $1.1\times10^{6}$ & \textbf{3.5}\\
 & $32\times32$ 16-QAM, 22\,dB, MDI, $N_\mathrm{s}=8$ & $3.7\times10^{-4}$ &  &  & 185 & 21.8 & 4{,}030 & $1.3\times10^{5}$ & \textbf{3.4}\\
$D=128$ & $64\times64$ 16-QAM, 22\,dB, MDI, $N_\mathrm{s}=8$ & $3.1\times10^{-4}$ & 833 (556) & 0.728 & 260 & 41.8 & 10{,}840 & $3.3\times10^{4}$ & \textbf{3.6}\\
\matchedworkloads{\textit{Arpeggio}$^\mathrm{d}$\quad Time, energy relative to Chord}
  {0.84$\times$, 0.89$\times$}{0.68$\times$, 0.67$\times$}{0.72$\times$, 0.85$\times$}\\
$D=32$ & $16\times16$ 16-QAM, 20\,dB, MDI, $N_\mathrm{s}=32$ & $3.6\times10^{-4}$ & 1{,}000 (645) & 0.187 & 96.9 & 56.6 & 5{,}480 & $9.4\times10^{4}$ & \textbf{5.4}\\
$D=64$ & $32\times32$ 16-QAM, 22\,dB, MDI, $N_\mathrm{s}=8$ & $3.6\times10^{-4}$ & 1{,}000 (645)$^\mathrm{c}$ & 0.378 & 172 & 14.7 & 2{,}540 & $1.8\times10^{5}$ & \textbf{8.6}\\
$D=128$ & $64\times64$ 16-QAM, 22\,dB, MDI, $N_\mathrm{s}=8$ & $2.7\times10^{-4}$ & 833 (556)$^\mathrm{c}$ & 0.732 & 243 & 30.0 & 7{,}290 & $4.6\times10^{4}$ & \textbf{4.8}\\
\midrule
\multicolumn{10}{@{}p{0.985\textwidth}@{}}{\emph{Published FPGA context, different technology:} PIMI (Zhu et al., 2026; AMD Alveo U55C FPGA, 258.1\,MHz), $16\times16$ 16-QAM single-stage, 32 trials of 64 steps: 600\,\textmu s per instance per kernel, about $1.6\times10^{4}$ instances/s with ten kernels (derived: 100{,}000 in 6.17\,s with transfers), no energy reported.}\\
\bottomrule
\end{tabular}
\\[2pt]
\parbox{0.985\textwidth}{\footnotesize $^\mathrm{a}$Fixed-point BER, rows 1--6: 16,000, 16,000, 396,000, 8,000, 300,000 and 300,000 uses; rows 7--9 share rows 3, 5, 6's samples.
Zeros mean no observed errors. Rows 2/4's respective one-sided 95\% erroneous-use bounds, $(1.87,3.74)\times10^{-4}$, also bound BER.
Row 1: only $K=1$ around MMSE at PIMI's operating point; row 2's radius rule skips sub-problems for most uses.
$^\mathrm{b}$One nominal decision/spin/sweep; energy includes re-tests, counts exclude them.
$^\mathrm{c}$One closure pass; row 9 misses SS hold by 0.2\,ps on one internal path. SS: 0.72\,V, 125\,$^\circ$C, worst-case RC; otherwise TT.
$^\mathrm{d}$Scale rows 3/5/6's cycles by \paperref{sec:res-price}{Section}'s RTL ratios for Arpeggio. Pairs share clocks (1.00/1.00/1.20\,ns at 16/32/64 users) and power stimuli (20 captured MDI sub-problems per $K$). $D=32$ Chord had one closure pass. These Chord builds draw 1/6/26\% more power on rows 3/5/6's detection streams than on captures.}
\par\vspace{-11pt}
\end{table*}

\looseness=-1\emph{Equal sweeps favor SA for 16-QAM.} One-comparator SA has lower BER than default Chord at P1/P2 (P3 unresolved; \paperref{tab:abl}{Table}) and needs 0.44--1.40\,dB less SNR (\paperref{tab:ber}{Table}).
It costs 23--59$\times$ Chord's cycles (\paperref{sec:cycles}{Section}); update order, cooling, acceptance law and pinning also differ.

\looseness=-1\emph{Default Chord's modeled cycle budget.} We re-tune SA per $S$ and cycle limit $B$ (0.5--3$\times$ default Chord's cycles, \paperref[(a,b)]{fig:price}{Fig.}).
At $B=1$, one-comparator SA has 2.2$\times$ [2.0, 2.3] and 4.5$\times$ [4.2, 4.8] Chord's BER at P1 and P2, using 0.90/0.71$\times$ its cycles.
Arpeggio (\eqref{eq:sca}, $T=0.1$, $q=0$) leads at P1 with 0.54$\times$ [0.49, 0.59] BER and 0.85$\times$ cycles; P2 is unresolved at 0.97$\times$ [0.89, 1.07] BER and 0.65$\times$ cycles.
At P3, Arpeggio is unresolved; SA trails at every $B$.
At 64 users ($\Ns=8$, $B=1$), Arpeggio has 0.82$\times$ [0.74, 0.89] Chord's BER at 0.56$\times$ cycles.
Fixed-point BER also favors Arpeggio at P1 and 64 users (0.54/0.85$\times$); P2 is unresolved (0.98$\times$).

\looseness=-1\emph{Re-tuned Chord.} Tuning $T$, $q$ and the start as for SA retains the default at P1. At P2 and 64 users, re-tuned Chord has 0.76$\times$ [0.69, 0.84] and 0.63$\times$ [0.57, 0.69] default Chord's BER at 1.18/3.3$\times$ its cycles.
At these two loads, Arpeggio at $B=1$ has 1.27/1.30$\times$ re-tuned Chord's BER. At re-tuned Chord's larger budgets, Arpeggio/Chord BER ratios fall to 0.62$\times$ [0.55, 0.70] and 0.20$\times$ [0.16, 0.24], with modeled cycle ratios of 0.95/0.98$\times$.

\looseness=-1\emph{Post-layout at equal clocks.} On matched 16-QAM stimuli at 16/32/64 users, Arpeggio ($B=1$) takes 0.84/0.68/0.72$\times$ default Chord's time and 0.89/0.67/0.85$\times$ its energy (\paperref{tab:asic}{Table}, note d). At P1, Arpeggio takes 56.6\,\textmu s at 1\,GHz and Chord 67.2\,\textmu s (77.2\,\textmu s at 870\,MHz). On the 64-user replay inputs, the Arpeggio/Chord cycle ratio is 0.62 in RTL, 1.29$\times$ the model's 0.48. Re-tuned Chord comparisons use modeled cycles only.

\emph{Parallel trial makes too few flips.} At $1+\ell$ cycles/iteration, PT fits at most 0.65 flips per spin in Chord's cycles.
From random starts, PT has 1.40$\times$ [1.04, 1.90], 14$\times$ and 2,500$\times$ Chord's BER at P1--P3. Re-tuned $\mathbf{d}=\mathbf{0}$ starts give 2.8--4.5$\times$.
At five cycles per iteration~\cite{matsubara2018}, PT trails at P1 on shared uses (1.38$\times$ [1.06, 1.84]) but is unresolved on all uses (1.27$\times$ [0.97, 1.67]). At two cycles, it wins only at P1.

\looseness=-1\emph{Most coloring gain comes from $P$ colors.} At P1/P2 in \paperref[(c)]{fig:price}{Fig.}, fully synchronous updates give 12--15$\times$ Chord's BER. Tuned $P$ colors give 0.97/0.74$\times$ its BER, recovering 88\% [76, 102] and 90\% [81, 99] of the log-BER gain from one to $N/2$ colors.
More colors serialize tests. The best ($N/4$) lowers tuned $P$ colors' BER by 35--51\%; proper coloring ($N/2$) lowers it by 29--30\% at 16--32$\times$ the decision steps.
At 16 users, $N/2$ colors select Chord's $(q,T)$, whereas $P$ to $8P$ select $q=0.2$. At Chord's $(q,T)$, $4P$ and $8P$ give 0.71/0.77$\times$ its BER.

\subsection{Chord at Equal Anneal Counts}\label{sec:res-ber}
\begin{figure}[!t]
\centering
\includegraphics[width=\columnwidth]{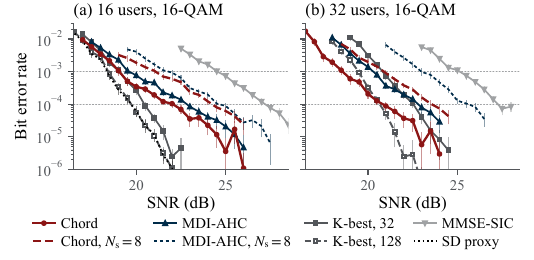}
\par\vspace{-14.3pt}
\caption{Chord's largest gain over MDI-AHC: 32 users. Bars: 95\% CIs. Chord/MDI-AHC use published anneal counts (\paperref{sec:setup}{Section}; solid) or $\Ns=8$ (dashed). Zero-error points omitted. Capped sphere-decoder (SD) proxy~\cite{agrell2002closest}: \paperref{sec:setup}{Section}'s fallback; 98 down to 1 erroneous uses above 18\,dB. Baselines: our MDI-AHC reimplementation~\cite{singh2024mdi}, K-best~\cite{guo2006kbest}, and MMSE-SIC~\cite{liu2009sic}.}
\label{fig:ber}
\vspace{-10pt}
\end{figure}

\looseness=-1\emph{MDI-AHC.} Arpeggio's tests against Chord use modeled cycle budgets at fixed SNRs (\paperref{sec:res-price}{Section}). Here we sweep SNR for Chord and MDI-AHC with the same wrapper and anneal counts (\paperref{tab:ber}{Table}, \paperref{fig:ber}{Fig.}). At BER $10^{-3}$, Chord saves 0.55 [0.29, 0.88], 1.71 [1.45, 2.00] and 0.68\,dB [0.50, 0.87] (16/32-user 16-QAM, 16-user QPSK).
Our MDI-AHC trails the published curves by 0.30/0.36/0.18\,dB, giving Chord gains of about 0.26 (unresolved), 1.35 and 0.5\,dB over those curves.

\looseness=-1\emph{K-best loses ground as users increase.} At published $\Ns$, 16-user Chord and 32-candidate K-best have an unresolved SNR difference at BER $10^{-3}$ in both modulations. At $10^{-4}$, Chord needs 1.60\,dB [1.08, 1.88] more for 16-QAM and 0.07\,dB more for QPSK.
At 32 users, Chord saves 2.23/1.70\,dB (16-QAM) and 0.98/0.78\,dB (QPSK) at $10^{-3}$/$10^{-4}$. With $\Ns=8$ (32-user 16-QAM), the first-target CIs overlap and Chord needs 1.03\,dB more at the second (\paperref{tab:ber}{Table}).
In 16-QAM at published $\Ns$, 128-candidate K-best leads at 16 users. At 32 it needs 0.9\,dB more SNR at $10^{-3}$ and 0.2\,dB less at $10^{-4}$ (\paperref{fig:ber}{Fig.}).
At 64 users, 128- to 32-candidate K-best has 2.0$\times$ [1.7, 2.3] to 18$\times$ [14, 24] \paperref{tab:asic}{Table}'s fixed-point Chord BER.

\subsection{GPU and ASIC Cost Boundaries}\label{sec:res-hw}
\emph{GPU cost of copy coloring.} Whole-MDI integer kernels take 0.31\,ms/detection at P1 and 4.2\,\textmu s at P3. P2's $\mathbf{J}$ exceeds CUDA shared memory. At P1, disabling coloring costs 10.5$\times$ and removing pinning ($q=0$) costs 2.2$\times$.

\looseness=-1\emph{Energy per detection and per decision.} In all three matched 16-QAM workloads (\paperref{tab:asic}{Table}, note d), Arpeggio uses less energy per detection with 32--64 sweeps to default Chord's 128.
At full load, each nominal decision costs 2.7--3.6\,pJ for Chord (32--128 lanes, at most 33\% variation) and 4.8--8.6\,pJ for Arpeggio. Each spin counts once per sweep. Energy includes re-tests.
Inserted cells with propagated activity account for 17.9--34.5\% of zero-delay power estimates.

\looseness=-1\emph{PIMI comparison.} In 16-QAM, PIMI's 25\,dB $E_b/N_0$ equals 31.02\,dB SNR ($E_b/N_0=\mathrm{SNR}/4$ in linear units~\cite{zhu2026pim}). On our draws, PIMI (BER $6.22\times10^{-4}$) and MMSE-SIC ($6.2\times10^{-6}$) beat $K=1$ Chord (\paperref{tab:asic}{Table}). MDI saw zero errors, leaving its BER difference from MMSE-SIC unresolved.
Our B200 PIMI kernel uses published trial/step counts (\paperref{tab:abl}{Table} embeds PIMI in MDI). At P3, whole-MDI Chord CUDA takes 0.72--0.74$\times$ PIMI's time and PIMI has 36--125$\times$ Chord's BER. At 31.02\,dB, Chord takes 0.92--0.93$\times$ PIMI's time for $K=1$ and 12--18$\times$ for multi-stage Chord, mostly in the wrapper.

\looseness=-1\emph{Full-carrier throughput.} At P1 (16 users, 20\,dB, $\Ns=32$, mean 56.6\,\textmu s/detection), a fully occupied 100\,MHz NR carrier (30\,kHz spacing, 3,276 subcarriers $\times$ 28,000 symbols/s) would need about 5,200 Arpeggio engines, 970\,mm$^2$ and 500\,W (86\,nJ/bit, host work excluded).
At $\Ns=8$, \paperref{tab:asic}{Table}'s estimates imply 20\,nJ/bit for 32-user Arpeggio at 22\,dB and 1.02\,nJ/bit for 16-user Chord at 31.02\,dB (note a).

\section{Limitations and Conclusion}\label{sec:concl}
\emph{Fixed-point accuracy.} For 16-QAM, Chord's fixed/float BER ratio has paired 95\% CI upper bounds of 1.04/1.07/0.99 at 16/32/64 users, below the 1.10 cutoff. Arpeggio passes at 32/64. At 16 users (P1), its ratio is 1.02$\times$ [0.93, 1.12]. The interval spans both equal BER and the cutoff.

\emph{Commit width.} Both routed engines commit one flip/cycle. At $W$ modeled Chord flips/cycle, Arpeggio has lower 16-QAM BER than re-tuned Chord through $W=2$ at 32 users and $W=4$ at 64. Wider tested cases are unresolved. The lead over default Chord holds for all $W$ at 16/64 users.

\emph{Conclusion.} On this shared datapath, Arpeggio beats default Chord in BER at 16/64 users in 0.84/0.72$\times$ its estimated post-layout time at equal clocks. At 32/64 users it beats re-tuned Chord in BER using no more modeled cycles.

\section*{Content Generated by AI}
Claude Opus 5.5 assisted experiments and generated figures/tables; OpenAI Codex revised Figs.\ 1--3 and Table IV.

\clearpage
\nobalance
\bibliographystyle{IEEEtran}
\bibliography{IEEEabrv,refs}

\end{document}